\documentclass[aps,prl,reprint,amsmath,amssymb,nofootinbib]{revtex4-2}
\usepackage[T1]{fontenc}
\usepackage{lmodern,graphicx,microtype}
\usepackage{empheq}
\usepackage[hidelinks]{hyperref}
\hypersetup{pdfauthor={Qinghao Yan},pdftitle={Geometric Pricing of Sandpile Waves: From Scale Invariance to Local Dissipation}}
\newcommand{\letterhead}[1]{\par\emph{#1.}\enspace\ignorespaces}
\newcommand{\mainhead}[1]{\par\emph{#1.}---\ignorespaces}
\newcommand{\xRef}[1]{\ref*{#1}}
\newcommand{\xEq}[1]{\textup{(\ref*{#1})}}
\begin{document}

\title{Geometric Pricing of Sandpile Waves: From Scale Invariance to Local Dissipation}
\author{Qinghao Yan}
\email{yanqh@fudan.edu.cn}
\affiliation{Institute of Modern Physics, Fudan University, Shanghai 200433, China}
\affiliation{Sunup Fusion, Shanghai 200433, China.}
\date{\today}
\begin{abstract}
In the Abelian sandpile, a classic model of self-organized criticality, a single grain can trigger an avalanche that unfolds in waves.
The sites toppled in a wave form its footprint. Even footprints of identical shape can occur at different rates.
We apply a recent theorem by OpenAI on Euclidean tensor pricing to predict these rates from a difference in configurational entropy, and find that \textbf{a one-bit increase in this difference doubles the frequency of waves with that footprint.}
Summing these frequencies recovers the cumulative $1/A$ wave-area law in two dimensions.
For waves covering at least $s$ sites, the mean count per grain scales as $s^{-1/3}$ in three dimensions and $\sqrt{\ln s/s}$ in four.
In two dimensions, a local drain at distance \(r\) from a fixed source introduces a characteristic wave area $r^2$.
Below this scale, wave counts remain unchanged.
Above it, the fraction of waves retained approaches the fraction of grains escaping through the outer boundary.
Almost every surviving large wave surrounds the drain without toppling it, leaving a hole in its footprint.
\end{abstract}
\maketitle
\begin{figure*}[t]
\centering
\includegraphics[width=\linewidth]{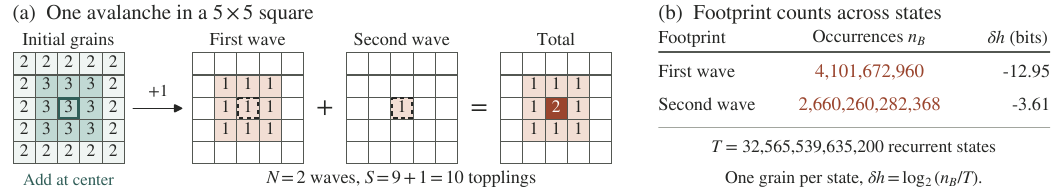}\par
\includegraphics[width=\linewidth]{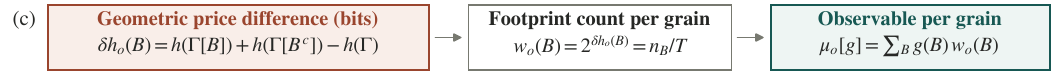}
\caption{\textbf{From wave footprints to physical observables.}
(a) Adding one grain at the center of a recurrent configuration produces two waves of areas nine and one. Only the second lies entirely within the dashed window.
(b) For each footprint shown in (a), $n_B$ counts all occurrences across the $T$ recurrent states, regardless of wave order. For the nine-site footprint, the spanning-tree counts of the footprint and its complement give $n_B=192\times21{,}362{,}880$~\cite{chaiken}.
(c) Geometric pricing determines the mean occurrence rate of each footprint. Different choices of $g(B)$ yield different physical observables from the same weights.\label{fig:1}}
\end{figure*}
\begin{figure}[t]
\centering
\includegraphics[width=\linewidth]{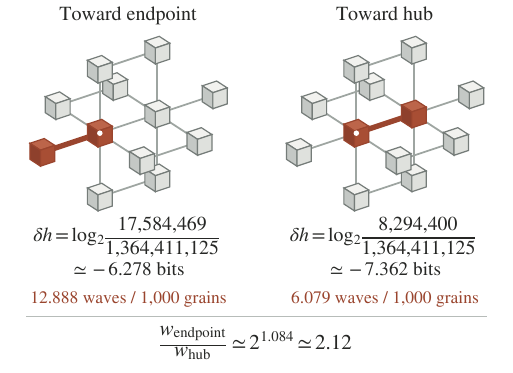}
\caption{\textbf{Same shape, different frequencies.} The white dot marks the source on a twelve-site subset of the cubic lattice. Each missing neighbor contributes one edge to the sink. Both highlighted footprints have a single spanning tree. Their frequency ratio, $2^{1.084}\simeq 2.12$, arises entirely from the different spanning-tree counts of their complements.\label{fig:2}}
\end{figure}

In the sandpile model of Bak, Tang, and Wiesenfeld, slow driving produces avalanches over a wide range of sizes, a key feature of self-organized criticality~\cite{btw87,btw88}. Avalanche-like activity also occurs in tokamak plasmas~\cite{offaxis,kstar} and in Barkhausen jumps in magnetic films~\cite{barkhausen}. A sandpile avalanche unfolds in waves~\cite{waves}. The sites that topple in each wave form its \emph{footprint} (Fig.~\ref{fig:1}a). Even footprints of identical shape can occur at different rates because they leave different regions untouched (Fig.~\ref{fig:2}).
We combine \emph{Euclidean tensor pricing}~\cite{tensor} with the wave--forest correspondence~\cite{waves,bhj} to predict these rates from differences in configurational entropy. Summing them recovers classical wave scaling laws~\cite{hu,scale}. With a local drain~\cite{jeng,ruelle}, we determine which wave sizes become less frequent and how often previously forbidden footprints occur.

\mainhead{Geometric pricing of waves}%
In an open box $D$ of side $L$ in $d=2,3,4$ dimensions, a site with at least $2d$ grains topples, sending one grain in each lattice direction. Edges leaving $D$ lead to a common sink $\partial$, with parallel edges counted separately. We add one grain at $o$ to a uniformly sampled recurrent configuration~\cite{dhar,survey}. The expectation $\mathbb E_o$ fixes $o$, while uniform driving averages over all sources.
To start a wave, topple the unstable source once, then hold it fixed until all other sites are stable. Repeat if necessary. Each site topples at most once per wave~\cite{waves}. Let $W_j$ be the footprint of wave $j$ and $u(y)$ the number of topplings at $y$. The wave count $N$ and total topplings $S$ satisfy~\cite{bhj}
\[
 N=u(o),\qquad S=\sum_{j=1}^{N}|W_j|=\sum_{y\in D}u(y).
\]
In Fig.~\ref{fig:1}(a), $N=2$ and $S=9+1=10$.

On a finite connected graph $H$ with a sink, the recurrent configurations form a finite Abelian group $K(H)$ of order $n$ under addition followed by stabilization~\cite{dhar,survey}. Its addition table defines a tensor over $\mathbb C$, $T_H(a,b,c)=\mathbf 1_{\{a+b=c\}}$. Each group character $\chi$ turns addition into multiplication, $\chi(a+b)=\chi(a)\chi(b)$. Orthogonality of the $n$ characters in $\widehat{K(H)}$ gives~\cite{fourier}
\begin{equation}\label{eq:characters}
 T_H(a,b,c)=\frac{1}{n}\sum_{\chi\in\widehat{K(H)}}
      \chi(a)\chi(b)\overline{\chi(c)} .
\end{equation}
In the Fourier basis, the two inputs and the output share a single character label, so the tensor is diagonal~\cite{strassen}. To price this tensor, we place the three indices at the vertices of a triangle fixed across all graphs. Half its perimeter, $p_\triangle$, is the price of one shared bit. The $n$ possible labels therefore cost $p_\triangle\log_2 n$ [Theorem~1.1(i) of Ref.~\cite{tensor}].
The burning bijection pairs recurrent configurations with spanning trees~\cite{burn}, so $n$ equals the tree count $\tau(H)$. In bits, the price is
\begin{equation}\label{eq:1}
 h(H)=\frac{\operatorname{price}(T_H)}{p_\triangle}=\log_2\tau(H).
\end{equation}
\emph{Since all recurrent states are equally likely, $h(H)$ is the stationary configurational entropy}~\cite{shannon}.

Let $\Gamma$ denote the box graph with its sink. Add one grain at $o$ to each recurrent state. For $o\in B\subseteq D$, count every wave with footprint $B$, including repeats within an avalanche. These occurrences are in one-to-one correspondence with pairs of spanning trees, one on $\Gamma[B]$ rooted at $o$, the other on $\Gamma[B^c]$ rooted at $\partial$~\cite{waves,bhj}.
If either induced graph is disconnected, $w_o(B)=0$. Otherwise $B$ is an \emph{allowed footprint} and any two such trees can be paired. Dividing the number of pairs by the number of recurrent states gives the mean count per grain,
\begin{equation}\label{eq:2}
\begin{aligned}
 w_o(B)&=\mathbb E_o\sum_{j=1}^N\mathbf 1_{\{W_j=B\}}\\
       &=\frac{\tau(\Gamma[B])\,\tau(\Gamma[B^c])}{\tau(\Gamma)}
        =2^{\delta h_o(B)} .
\end{aligned}
\end{equation}
Here $\delta h_o(B)=h(\Gamma[B])+h(\Gamma[B^c])-h(\Gamma)$ compares the combined configurational entropies of the two regions with that of the whole pile. \emph{A one-bit increase in this difference doubles the mean count per grain.}
The price difference accounts for how the untoppled sites connect to one another and to the sink, so even identically shaped footprints can occur at different rates (Fig.~\ref{fig:2}).

\mainhead{From footprints to observables}%
If a footprint $B$ contributes $g(B)$, collecting all occurrences of the same footprint gives the mean per added grain,
\begin{equation}\label{eq:observable}
 \boxed{\mu_o[g]\equiv\mathbb E_o\sum_{j=1}^{N}g(W_j)=\sum_B g(B)\,w_o(B)}\,.
\end{equation}
For a footprint event $E$, we write $\mu_o[E]=\mu_o[\mathbf 1_E]$ for the mean number of waves satisfying $E$ per added grain. The weights are the same in each of the following measurements.
\begin{itemize}
\item $g=1$ counts waves. With $g(B)=|B|$ we count all topplings, including repeated visits in different waves.
\item Taking $g(B)$ to be the number of sink edges incident to $B$ counts grains lost. Its mean is one by stationarity.
\item $g(B)=\mathbf 1_{\{|B|\ge s\}}$ counts waves covering at least $s$ sites. For the avalanche in Fig.~\ref{fig:1}a this count is two at $s=1$, one at $s=9$, and zero at $s=10$.
\end{itemize}

The most useful choice is $g(B)=\mathbf 1_{\{y\in B\}}$ for a single site $y$. Every wave that visits $y$ topples it once, so the sum in Eq.~\eqref{eq:observable} counts all topplings there. In stationarity the grain added at $o$ balances the mean net outflow, $\Delta\mathbb E_o u=e_o$, where $e_o$ is a unit vector and $\Delta$ is the degree-minus-adjacency matrix with the sink row and column removed. Inverting gives the sandpile Green function~\cite{dhar}
\begin{equation}\label{eq:local-activity}
 \sum_{B\ni y}w_o(B)=\mathbb E_o u(y)=G(o,y),
 \qquad G=\Delta^{-1}.
\end{equation}
Every wave topples its source once, so setting $y=o$ gives the mean number of waves per grain, $\mathbb E_oN=G(o,o)$. This lets us convert footprint counts into probabilities. Add one grain at $o$ to each recurrent state and pool the waves. An avalanche of $N$ waves contributes $N$ entries. Choosing one entry uniformly gives~\cite{kkw}
\begin{equation}\label{eq:wave-probability}
 \boxed{\mathbb P_{\mathrm{wave},o}(B)
 =\frac{w_o(B)}{\mathbb E_oN}
 =\frac{w_o(B)}{G(o,o)}}\,.
\end{equation}
Equivalently, draw a uniform forest rooted at $o$ and $\partial$ and keep the sites in the tree at $o$. 

\mainhead{Wave areas in two dimensions}%
Consider an open square of side $L$ driven at its center $o$. For a site $y$ at a distance of order $L^x$ from $o$, with $0<x<1$, we combine Eqs.~\eqref{eq:local-activity} and~\eqref{eq:wave-probability} with the logarithmic decay of the planar Green function~\cite{lawler} to obtain
\begin{subequations}\label{eq:point}
\begin{align}
 G(o,y)&=\frac{1}{2\pi}\ln\frac{L}{1+|y-o|}+O(1),\label{eq:point-green}\\
 \mathbb P_{\mathrm{wave},o}(y\in B)
 &=\frac{G(o,y)}{G(o,o)}\longrightarrow 1-x .\label{eq:point-visit}
\end{align}
\end{subequations}
For wave area $A=|B|$, define $X=\ln A/(2\ln L)$, so $X\ge x$ means $A\ge L^{2x}$. Such a wave must reach a distance of order $L^x$ from the source.

For small fixed $\epsilon>0$, we sample one site uniformly from each of two annuli centered at $o$ with inner radii $L^{x-\epsilon}$ and $L^{x+\epsilon}$. The probability that a wave with $X<x$ reaches the outer site or one with $X\ge x$ misses the inner site vanishes as $L\to\infty$ (Appendix~\ref{app:plane} and Ref.~\cite{abnw}).
The outer and inner visit probabilities therefore bound the fraction of waves with $X\ge x$ from below and above, up to vanishing errors. By Eq.~\eqref{eq:point-visit}, these bounds approach $1-x-\epsilon$ and $1-x+\epsilon$, respectively. Taking $L\to\infty$ and then $\epsilon\downarrow0$ gives $\mathbb P_{\mathrm{wave},o}(X\ge x)\to1-x$.

For a fixed interval $I=(u,v]$ with $0\le u<v\le 1$, subtracting the limiting tails at $u$ and $v$ gives the fraction of waves in $I$. Multiplying this fraction by the mean number of waves per grain, $G(o,o)\sim\ln L/(2\pi)$, yields
\begin{subequations}\label{eq:planar}
\begin{empheq}[box=\fbox]{align}
 \mathbb P_{\mathrm{wave},o}(X\in I)&\longrightarrow v-u,\label{eq:planar-probability}\\
 \mu_o[X\in I]&\sim\frac{\ln L}{2\pi}(v-u).\label{eq:planar-count}
\end{empheq}
\end{subequations}
\emph{In the large-system limit, equal intervals of logarithmic area contain equal fractions of waves.} Equation~\eqref{eq:planar-probability} gives the cumulative form of the classical $dA/A$ law~\cite{waves,hu,scale}. The same law holds when each grain is added at a site chosen uniformly at random (Fig.~\xRef{fig:planar} in the Supplemental Material~\cite{supp}).

\mainhead{Wave volumes in higher dimensions}%
Taking the wave volume $V=|B|$ as the observable in Eq.~\eqref{eq:observable} gives the mean number of topplings per grain. In a uniformly driven box of side $L$, this mean grows as $L^2$ in both three and four dimensions.
A fixed fraction of these topplings occurs in waves of volume $V\asymp v_L$. \emph{In three dimensions, these waves occupy a macroscopic fraction of the box ($v_L\asymp L^3$). In four dimensions, this fraction shrinks as $1/\ln L$ ($v_L\asymp L^4/\ln L$).} Each such wave contributes on the order of $v_L$ topplings, so the mean number of these waves per grain scales as $L^2/v_L$.

On the infinite lattice, let $F_d(s)$ be the mean number of waves covering at least $s$ sites per grain added at a fixed source. Choosing $L$ so that $v_L\asymp s$, we obtain $F_d(s)\asymp L^2/s$ (Appendix~\ref{em:volume}). Substituting the two volume scales yields
\begin{equation}\label{eq:tail}
 \boxed{F_3(s)\asymp s^{-1/3},\qquad
 F_4(s)\asymp\sqrt{\frac{\ln s}{s}}}\, .
\end{equation}
Here $\asymp$ denotes upper and lower bounds by positive constant multiples at large scales. Since $G_\infty(o,o)$ is finite, the pooled wave fraction $F_d(s)/G_\infty(o,o)$ has the same scaling [Eq.~\eqref{eq:wave-probability}].
These tails agree with the predicted density exponents $4/3$ and $3/2$ and the logarithmic correction in four dimensions~\cite{scale}. They sharpen earlier upper bounds for the source tree~\cite{lls,HS} (Sec.~\xRef{app:volume}).

\begin{figure}[t]
\centering
\includegraphics[width=.97\linewidth]{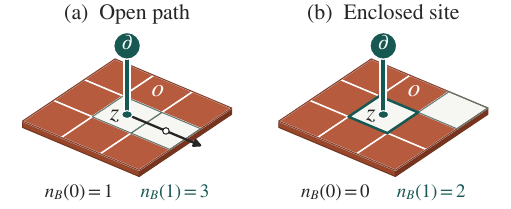}
\caption{\textbf{How a local drain makes a hole possible.}
Both waves topple seven sites (rust) on a $3\times3$ square and leave $z$ untoppled.
(a) A path of untoppled sites connects $z$ to the boundary (arrow).
(b) The two untoppled sites share a corner but no edge. Within the complement, $z$ reaches $\partial$ only via the new channel (teal).
One addition at $o$ per recurrent state gives $n_B(k)$ occurrences of footprint $B$, or $n_B(k)/T$ per grain. Opening the drain raises the number of recurrent states $T$ from $100\,352$ ($k=0$) to $137\,984$ ($k=1$).}\label{fig:holes}
\end{figure}

\mainhead{Opening a local drain}%
Figure~\ref{fig:2} shows that the frequency of a footprint depends on how its complement connects to the sink. We now change this connectivity directly by opening a drain at one interior site $z$. Adding $k\ge1$ parallel channels from $z$ to $\partial$ raises the toppling threshold at $z$ by $k$, so each toppling there dissipates $k$ extra grains. We use geometric pricing [Eq.~\eqref{eq:2}] to study two effects.
\begin{itemize}
\item \textbf{Drain strength.} At fixed $z$, we vary $k$ and track the frequency, shapes and sizes of waves with holes.
\item \textbf{Drain position.} At fixed $k$, we study how the distance from the source sets the area scale above which waves become less frequent in two dimensions.
\end{itemize}

Opening a drain increases the number of recurrent states and hence the configurational entropy. We denote the resulting change in the price of the whole pile by $\Delta h_k=h(\Gamma_k)-h(\Gamma)$, where $\Gamma_k$ is the graph with $k$ new edges and $\Gamma_0=\Gamma$. To compute the new denominator in Eq.~\eqref{eq:2}, we count spanning trees. Exactly $\tau(\Gamma)$ trees use no new edge. Each remaining tree uses just one, since the new edges are parallel. Removing it leaves a forest rooted at $z$ and $\partial$.

By the wave--forest correspondence~\cite{waves,bhj}, these forests count the waves produced by adding a grain at $z$ to each original recurrent state. The mean is $G(z,z)$ waves per grain [Eq.~\eqref{eq:local-activity}], giving $\tau(\Gamma)G(z,z)$ forests, each with $k$ choices for restoring the edge. Hence
\begin{equation}\label{eq:tree-ratio}
 2^{\Delta h_k}
 =\frac{\tau(\Gamma_k)}{\tau(\Gamma)}
 =1+kG(z,z).
\end{equation}
For one new channel, the fractional increase in the number of recurrent states equals the original mean wave count per grain added at $z$. In particular, opening one channel at the source ($z=o$) determines the mean wave count in the original pile through $\mathbb E_oN=2^{\Delta h_1}-1$.

From now on the source $o$ is fixed and $z\ne o$. Write $G_k$ for the Green function on $\Gamma_k$, with $G_0=G$, and $w_{o,k}(B)$ for the mean count of footprint $B$ per grain. Suppressing $o$, we write the mean count per grain and the pooled wave probability of an event $E$ as
\[
 \mu_k[E]=\sum_{B\in E}w_{o,k}(B),\qquad
 P_k(E)=\frac{\mu_k[E]}{G_k(o,o)} .
\]
The denominator $\mu_k[1]=G_k(o,o)$ is the mean number of waves per grain. For the original pile these conventions give $\mu_0=\mu_o$ and $P_0=\mathbb P_{\mathrm{wave},o}$ [Eq.~\eqref{eq:wave-probability}].

If $z$ topples, every new edge crosses from $B$ to $B^c$. Both regional prices stay fixed, while the price of the whole pile rises by $\Delta h_k$ bits. Equations~\eqref{eq:2} and \eqref{eq:tree-ratio} therefore give the same suppression factor for every such footprint,
\begin{equation}\label{eq:visited}
 w_{o,k}(B)=2^{-\Delta h_k}w_{o,0}(B)
 =\frac{w_{o,0}(B)}{1+kG(z,z)},\quad z\in B .
\end{equation}
If $z$ remains untoppled, the new edges lie within the complement (Fig.~\ref{fig:holes}). Such a wave leaves a \emph{hole} at $z$ (event $\mathcal H$) if no nearest-neighbor path of untoppled sites connects $z$ to the outer boundary. This would disconnect the complement in the original pile, so $P_0(\mathcal H)=0$.

Let $Z$ be the enclosed component containing $z$ and $C$ the rest of the complement, including the sink. A spanning tree of the complement joins trees on $Z$ and $C$ by exactly one of the $k$ new edges. Writing $\tau(U)=\tau(\Gamma[U])$, we obtain
\begin{equation}\label{eq:holeweight}
 w_{o,k}(B)=\frac{k}{1+kG(z,z)}
 \frac{\tau(B)\tau(Z)\tau(C)}{\tau(\Gamma)}
 \quad(B\in\mathcal H).
\end{equation}
The only factor depending on drain strength, $k/[1+kG(z,z)]$, is common to all footprints with holes and cancels upon conditioning on $\mathcal H$. In a finite box with fixed $z$ and $P_1(\mathcal H)>0$, every footprint event $E$ therefore satisfies, for each integer $k\ge1$,
\begin{equation}\label{eq:invariance}
 \boxed{P_k(E\mid\mathcal H)=P_1(E\mid\mathcal H)}\,.
\end{equation}
Summing Eq.~\eqref{eq:holeweight} over footprints with holes and dividing by $G_k(o,o)$ gives their share of all waves. Comparing with a single channel yields (Appendix~\ref{em:drain})
\begin{equation}\label{eq:k}
 \frac{P_k(\mathcal H)}{P_1(\mathcal H)}
 =\frac{k(1+\eta)}{1+k\eta},\quad
 \eta=G(z,z)-\frac{G(o,z)^2}{G(o,o)} .
\end{equation}
\emph{Adding channels increases the fraction of waves with holes while preserving their distribution of shapes and sizes.} Direct simulations support both predictions (Sec.~\xRef{app:tests}).

\begin{figure}[t]
\centering
\includegraphics[width=\linewidth]{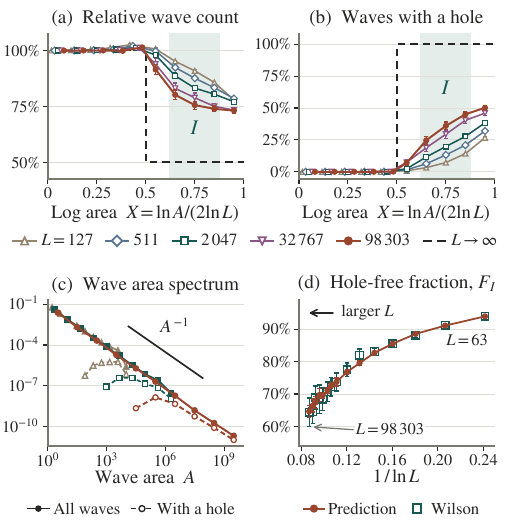}
\caption{\textbf{Wave suppression and hole formation above the drain scale.}
For $k=1$ and $r=\operatorname{round}(\sqrt L)$, Eq.~\xEq{eq:finite} predicts (a) the wave count relative to $k=0$ and (b) the hole fraction in bins of width $\Delta X=0.1$. Dashed steps show the limits in Eqs.~\eqref{eq:piece} and \eqref{eq:holelimit}. Points below $X=1/2$ are offset for clarity.
(c) Waves per grain per unit area for $L=127,2047,98\,303$.
(d) Hole-free fraction $F_I$ in the shaded interval $I=(0.62,0.88]$. Circles show predictions from the original pile and squares show independent Wilson estimates for the modified pile. Bars in (a), (b), and (d) show $\pm1.96$ standard errors.}\label{fig:scales}
\end{figure}

\mainhead{Modified area law}%
In an open square of side $L$, fix $k\ge1$ and place the drain at distance $r=|z-o|=L^{a+o(1)}$ from the central source, with $0<a<1$. Each wave that topples $z$ sends $k$ grains through the drain. Summing Eq.~\eqref{eq:visited} over these footprints and using Eq.~\eqref{eq:local-activity} gives the fraction $J_k$ of the input dissipated at the drain,
\[
 J_k=k\sum_{B\ni z}w_{o,k}(B)
 =\frac{kG(o,z)}{1+kG(z,z)}
 \longrightarrow 1-a .
\]
The limit follows from the logarithmic decay in Eq.~\eqref{eq:point-green}, since $G(o,z)\sim(1-a)G(z,z)$ and $G(z,z)\to\infty$. We denote this limiting flux fraction by $J=1-a$.

The drain sets an area scale $r^2$, or $X\simeq a$. As in Eq.~\eqref{eq:planar-count}, we count waves in a fixed interval $I=(u,v]$ of positive width by subtracting the two area tails. The drain reduces the mean visit count at a probe $y$ by $J_kG(z,y)$ [Eq.~\eqref{eq:J}]. Probes well inside radius $r$ are all about $r$ from the drain, so the leading shift cancels in the difference. Far outside $r$, $G(z,y)\sim G(o,y)$, so both tails retain the fraction $1-J_k\to a$. The resulting ratio of wave counts per grain is (Appendix~\ref{app:plane})
\begin{equation}\label{eq:piece}
 \boxed{R_I\equiv\frac{\mu_k[X\in I]}{\mu_0[X\in I]}\longrightarrow
 \begin{cases}
 1,&v\le a,\\
 a,&u\ge a .
 \end{cases}}
\end{equation}
Below the drain scale the leading count is unchanged. \emph{Above it, the fraction of waves retained in each log-area interval and the fraction of grains escaping through the outer boundary have the same limit, $a$.}

Below the drain scale, waves rarely reach far enough to enclose $z$. Above it, a wave without a hole either topples $z$ or leaves a path of untoppled sites from $z$ to the outer boundary. The price increase suppresses the first case [Eq.~\eqref{eq:visited}]. For $u>a$, planar crossing estimates show that the second is rarer still (Appendix~\ref{em:holes}). A vanishingly narrow strip around $a$ carries a vanishing fraction of waves, so the limiting probabilities also hold for fixed intervals that end or begin at $a$ (Sec.~\xRef{sm:planar}). We obtain
\begin{equation}\label{eq:holelimit}
 \boxed{P_k(\mathcal H\mid X\in I)\longrightarrow
 \begin{cases}
 0,&v\le a,\\
 1,&u\ge a .
 \end{cases}}
\end{equation}
\emph{In the limit, almost every wave above the drain scale surrounds an untoppled region containing the drain.}
The total spectra nearly overlap on log--log axes, while the hole fraction in the shaded interval grows with $L$ [Fig.~\ref{fig:scales}(b)--(d)]. Even though the original pile admits no holes, its wave forests suffice to predict their frequency after the drain opens [Eq.~\xEq{eq:finite}].

\mainhead{Discussion}%
Geometric pricing provides a direct physical interpretation of wave statistics by relating the frequency of a dynamical event to the configurational entropies of three static graphs [Eq.~\eqref{eq:2}]. This perspective simplifies the analysis of local perturbations. For example, opening a drain leaves both regional entropies unchanged for any footprint that visits it. Each additional bit of entropy gained by the whole pile therefore halves the frequency of every such footprint [Eq.~\eqref{eq:visited}]. For footprints with holes, increasing the drain strength shifts all price differences equally, immediately explaining why their relative frequencies remain unchanged [Eqs.~\eqref{eq:holeweight}--\eqref{eq:k}].

The connection between wave geometry and macroscopic transport is particularly striking in two dimensions. A single drain carries a finite fraction $J=1-a$ of the incoming flux even though the fraction of waves visiting it vanishes as $1/\ln L$ for fixed $k$ (Appendices~\ref{em:drain} and \ref{app:plane}). In the scaling limit, decreasing the distance exponent $a$ raises the fraction of waves with holes and reduces the total wave count relative to its $k=0$ value [Eqs.~\eqref{eq:piece} and \eqref{eq:allholes}]. A fraction $J$ of the original waves lie above the drain scale, and a fraction $1-J$ of this count survives. Almost all these surviving waves have holes [Eqs.~\eqref{eq:piece} and \eqref{eq:holelimit}]. Consequently, $\mu_k[\mathcal H]/\mu_0[1]\to J(1-J)$. \emph{The production rate of waves with holes is maximal when the drain and the outer boundary share the incoming flux equally.} In three and four dimensions, the hole fraction instead decays as $O(r^{2-d})$ (Sec.~\xRef{app:cut}).
For spatially distributed driving, the mean fraction of flux carried by the drain may no longer suffice to predict the rate of hole formation.

Extending the pricing approach to complete avalanches requires information about correlations between successive waves~\cite{successive} (see Sec.~\xRef{sm:avalanche} for a planar bound). More broadly, these results suggest investigating how localized transport barriers and dissipation reshape avalanche statistics in other physical systems, including tokamak plasmas~\cite{kstar} and magnetic materials~\cite{barkhausen}.

\begin{acknowledgments}
This work was sponsored by Natural Science Foundation of Shanghai (Key Support Project No.~26ZC1405000) and supported by the National Natural Science Foundation of China (Grant No.~12575231).
\end{acknowledgments}

\section*{AI Use Disclosure}
This study applies Theorem~1.1(i) on Euclidean tensor pricing from OpenAI's November 2026 preprint ``Euclidean geometry in the asymptotic spectrum of tensors''~\cite{tensor}. \href{https://github.com/openai/math#readme}{OpenAI reports} that an unnamed internal AI model produced the preprint.

For the present study, the author used OpenAI Codex (GPT-6) to explore how the theorem applies to sandpile waves, develop and check derivations, review related work, and interpret results. Codex also helped write and debug simulation and analysis code, run numerical tests, generate figures from model configurations and numerical records, develop Lean~4 proofs, and draft and revise the manuscript. The author set the research questions, selected the comparisons, and reviewed the physical interpretation. Checks directed by the author included exact enumeration on small lattices, comparisons with independent forest samples and direct toppling simulations, and Lean kernel checks of selected proofs under their stated assumptions. The author takes responsibility for the results and the manuscript.

\onecolumngrid
\clearpage
\twocolumngrid
\section*{End Matter}
\appendix
\setcounter{secnumdepth}{2}
% Core arguments for the Letter. Technical estimates and numerical checks follow in the Supplemental Material.
\section{Grain balance at a local drain}\label{em:drain}

Let $G_k$ be the Green function for $k$ extra edges from $z$ to the sink ($G_0=G$). The drain removes $J_k=kG_k(o,z)$ grains per addition on average [Eq.~\eqref{eq:local-activity}]. In the original network, inject one grain at $o$ and withdraw $J_k$ at $z$. Superposition gives the first identity~\cite{jeng}. Setting $y=z$ and $y=o$ gives the other two,
\begin{equation}\label{eq:J}
 \begin{aligned}
 G_k(o,y)&=G(o,y)-J_kG(z,y),\\
 J_k&=\frac{kG(o,z)}{1+kG(z,z)},\\
 G_k(o,o)&=G(o,o)-J_kG(o,z) .
 \end{aligned}
\end{equation}
Here $G_k(o,o)$ is the mean number of waves per grain. Since $[1+kG(z,z)]G_k(o,o)=G(o,o)(1+k\eta)$, dividing Eq.~\eqref{eq:holeweight} by $G_k(o,o)$ leaves the same factor $k/[G(o,o)(1+k\eta)]$ for every footprint with a hole. Summing these probabilities and taking the ratio to $k=1$ gives Eq.~\eqref{eq:k}.

For $z\ne o$, write $\tau=\tau(\Gamma)$ and let $T_3(E)$ count spanning forests of the original graph with three trees rooted separately at $o,z,\partial$ and source component in $E$. A wave forest on $\Gamma_k$ uses at most one new edge. Removing that edge gives such a three-root forest, with $k$ choices for restoring the edge. Forests using no new edge are unchanged. Dividing by the new tree count in Eq.~\eqref{eq:tree-ratio} gives
\begin{equation}\label{eq:three}
 \mu_k[E]=\frac{\mu_0[E]+kT_3(E)/\tau}{1+kG(z,z)}.
\end{equation}
To estimate $T_3(E)$, consider every cut along the path from $z$ to its root in a sampled ordinary wave forest. Weight each cut by the signed voltage drop toward the root for unit current injected at $z$. By current conservation the weights of all ways to reattach a given third tree sum to one. Section~\xRef{app:cut} gives the estimator used in Fig.~\ref{fig:scales}.

\section{From site visits to wave areas}\label{app:plane}

\letterhead{Why two crossings are rare}%
Let $\mathbb P_k^{\rm F}$ denote the uniform two-root forest law on $\Gamma_k$. The vertex set $B$ of the source component has law $P_k$ by Eq.~\eqref{eq:wave-probability}. Identifying the roots $o,\partial$ gives a uniform spanning tree. Edge labels let us split the roots again. Consider an annulus of ordinary lattice edges away from both roots and the drain. For a sufficiently large fixed ratio of outer to inner radius and sufficiently large inner radius, a free spanning tree in this annulus makes two vertex-disjoint crossings with probability bounded away from one [Lemma~4.1, Eq.~(5.3), and Corollary~6.3 of Ref.~\cite{abnw}]. Conditioning on the exterior can only wire boundary sites together. The free tree therefore stochastically dominates the restriction to the annulus~\cite{lp}.

Two disjoint crossings of a wide annulus require two crossings in each of a sequence of disjoint concentric subannuli of this fixed ratio. These events are increasing on disjoint edge sets. Negative association~\cite{lyons} bounds the joint probability by the product. The resulting bound decays as a positive power of the ratio of inner to outer radius.

\letterhead{Two probes}%
Take $0<x<1$, excluding $x=a$ when a drain is present. Choose independent uniform sites $y_\pm$ in annuli of inner radii $L^{x\pm\epsilon}$ and outer radii twice as large, with $3\epsilon<\min(x,1-x)$ and, for $k>0$, $3\epsilon<|x-a|$. A footprint of area below $L^{2x}$ covers at most an $O(L^{-2\epsilon})$ fraction of the outer annulus. A larger footprint reaches at least $c_1L^x$ from the source for an absolute $c_1>0$.

If the larger wave misses $y_-$, the forest path from $y_-$ to the sink is disjoint from the source tree. A path to the old boundary forces both trees to cross the annulus from $3L^{x-\epsilon}$ to $c_1L^x/2$. The same holds for a path to $z$ if $x<a$. If $x>a$, a path to $z$ instead forces two crossings from $2r$ to $L^{x-\epsilon}/2$. In each case the radii differ by a power of $L$, so the double crossing has probability $O(L^{-\delta})$ for some $\delta>0$. Thus
\begin{equation}\label{eq:bracket}
 \begin{aligned}
 P_k(y_+\in B)-O(L^{-2\epsilon})
 &\le P_k(X\ge x)\\
 &\le P_k(y_-\in B)+O(L^{-\delta}).
 \end{aligned}
\end{equation}
Each probability includes the random choice of probe.

\letterhead{The two slopes}%
For sites a fixed fraction of $L$ away from the boundary, the planar potential kernel gives $G(y,y')=c\ln[L/(1+|y-y'|)]+O(1)$ with $c=1/(2\pi)$~\cite{lawler}. For $r=L^{a+o(1)}$ we have $G(o,o)\sim G(z,z)\sim c\ln L$ and $G(o,z)\sim c(1-a)\ln L$. At fixed $k\ge1$, Eq.~\eqref{eq:J} gives $J_k\to1-a$, leaving a fraction $a$ to escape at the boundary.

A probe at distance $L^{x+o(1)}$ from $o$ lies at distance $L^{\max(x,a)+o(1)}$ from $z$ for $x\ne a$. The drain thus subtracts $(1-a)[1-\max(x,a)]$ from the ordinary scaled visit count $1-x$ in the limit. Multiplying Eq.~\eqref{eq:bracket} by $G_k(o,o)/(c\ln L)$ converts probe probabilities to scaled visit counts by Eqs.~\eqref{eq:local-activity} and \eqref{eq:wave-probability}. Taking $L\to\infty$ and then $\epsilon\downarrow0$ gives
\begin{equation}\label{eq:probe}
 \lim_{L\to\infty}\frac{\mu_k[X\ge x]}{c\ln L}
 =\begin{cases}
 a(2-a)-x,&x<a,\\
 a(1-x),&x>a .
 \end{cases}
\end{equation}
For $k=0$ the same argument gives $1-x$. Monotonicity and continuity of the limiting tail give the value at $x=a$. For $k\ge1$, the scaled total tends to $a(2-a)$ by Eq.~\eqref{eq:J}. Squeezing between nearby thresholds shows that every fixed $X$, including $0$ and $1$, has vanishing scaled mass. We may thus subtract the tails at $u$ and $v$ to count $(u,v]$, proving Eqs.~\eqref{eq:planar} and \eqref{eq:piece}. For $u<a<v$ the limiting scaled count is $(a-u)+a(v-a)$.

\section{Which waves enclose the drain?}\label{em:holes}

Fix $k\ge1$ and an interval $I=(u,v]$ of positive width. Its pooled probability has a positive limit by Eqs.~\eqref{eq:piece} and \eqref{eq:probe}. For $v<a$, choose $v<b<x<a$. A wave enclosing $z$ must extend beyond $L^x$. Yet a wave in $I$ hits a uniform probe in the annulus from $L^b$ to $2L^b$ with probability at most $O(L^{2(v-b)})$. Missing that probe while extending beyond $L^x$ forces the two disjoint crossings of Appendix~\ref{app:plane}. Thus the conditional hole fraction tends to zero.

For $u>a$, let $\mathcal D$ be the event that the forest uses a new edge. A hole requires such an edge. Forests on $\mathcal D^c$ contribute the first term in the numerator of Eq.~\eqref{eq:three}. Dividing their count per grain by $\mu_k[X\in I]$ gives $2^{-\Delta h_k}/R_I$ by Eq.~\eqref{eq:tree-ratio}. Thus
\begin{equation}\label{eq:nohole}
 \begin{aligned}
 P_k(\mathcal H^c\mid X\in I)
 &=\frac{1}{(1+kG(z,z))R_I}\\
 &\quad+\mathbb P_k^{\rm F}(\mathcal D\cap\mathcal H^c\mid X\in I).
 \end{aligned}
\end{equation}
Choose $a<b<x<u$. The source tree reaches beyond $L^x$. If $z$ topples, the forest omits every new edge. The converse can fail [Fig.~\ref{fig:holes}(a)]. On $\mathcal D^c$ with $z\notin B$, the path from $z$ to the old boundary and the source tree cross the annulus from $2r$ to $L^x$ disjointly. This case has conditional probability $O(L^{-\delta})$ by Appendix~\ref{app:plane}.

\begin{figure}[!h]
\begin{minipage}[c]{.55\columnwidth}
\includegraphics[width=\linewidth]{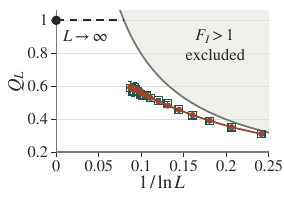}
\end{minipage}\hfill
\begin{minipage}[c]{.43\columnwidth}
\caption{\raggedright\textbf{Rescaling Fig.~\ref{fig:scales}(d).} For $k=1$ and $a=1/2$, Eq.~\eqref{eq:lograte} gives $Q_L=F_I\ln L/(4\pi)\to1$. The gray curve marks $F_I=1$.}\label{fig:lograte}
\end{minipage}
\end{figure}

On $\mathcal D$, removing the new edge splits the sink tree into trees at $z$ and $\partial$. Without a hole these two trees must be adjacent along an original edge. If the tree at $z$ reaches distance $L^b$ from $o$, it crosses from $2r$ to $L^b/2$ alongside the source tree. Otherwise the tree at $\partial$ comes within $2L^b$ of $o$ and crosses out to $L^x$ alongside it. Thus the second term in Eq.~\eqref{eq:nohole} is also $O(L^{-\delta})$, reducing $\delta>0$ if needed. Since $R_I\to a$ and $G(z,z)\sim c\ln L$, we obtain for $u>a$ (Fig.~\ref{fig:lograte})
\begin{equation}\label{eq:lograte}
 (\ln L)\,P_k(\mathcal H^c\mid X\in I)
 \longrightarrow \frac{2\pi}{ka}.
\end{equation}

By Eq.~\eqref{eq:probe}, the strip $|X-a|\le\epsilon$ has limiting mass $O(\epsilon)$. Removing it and letting $\epsilon\downarrow0$ gives Eq.~\eqref{eq:holelimit} also for $v=a$ or $u=a$. The rate in Eq.~\eqref{eq:lograte} still requires $u>a$. Only $X>a$ contributes holes in the limit, so
\begin{equation}\label{eq:allholes}
 P_k(\mathcal H)\longrightarrow
 \frac{a(1-a)}{a+a(1-a)}=\frac{1-a}{2-a}.
\end{equation}

\section{Wave volumes in higher dimensions}\label{em:volume}

In a box $D$ of side $L$ without a local drain, let $V=|B|$ and $\bar\mu_D=|D|^{-1}\sum_{o\in D}\mu_o^D$. The mean activity per grain $\bar\mu_D[V]$ is of order $t_L=L^2$.

\letterhead{Suppressing large waves}%
Mark each site independently with probability $1-e^{-\lambda}$. In an independent uniform spanning tree, contract the paths from all marked sites to the sink into one grounded vertex. Let $D_\lambda$ be the remaining sites. The number of tree completions cancels the denominator of the footprint weight in Eq.~\eqref{eq:2}. Each wave forest contributes once if its source component avoids all marks, an event of probability $e^{-\lambda V}$ [Eq.~\xEq{hd:ground}]. We always divide the source sum by the original $|D|$, assigning zero to removed sources.

Define $\mathcal T_D(\lambda)=\bar\mu_D[V e^{-\lambda V}]$. The first and second volume moments per grain on $D_\lambda$, averaged as above, give $\mathcal T_D$ and $-\mathcal T_D'$. Counting pairs of sites by Wilson's algorithm~\cite{wilson} relates the second moment to the capacity of a loop-erased walk. For a walk of duration $t$, the capacity scale $b(t)$ is $\sqrt{t}$ in three dimensions and $t/\ln(e+t)$ in four~\cite{lawler,HS}. With $v(t)=t\,b(t)$ and $v_L=v(t_L)$, Sec.~\xRef{app:volume} gives
\begin{equation}\label{em:moment}
 -\mathcal T_D'\gtrsim \mathcal T_D^2 b(\mathcal T_D),\qquad
 \bar\mu_D[V^2]\lesssim t_L v_L .
\end{equation}
The first bound holds in irregular domains and the second in the original box. Since $v'\ge b$, we have $(1/v(\mathcal T_D))'\gtrsim1$. Integration gives $\mathcal T_D(1/s)\lesssim v^{-1}(s)$. Thus the activity below $s$ is at most $e\mathcal T_D(1/s)$, while
\begin{equation}\label{em:upper}
 \bar\mu_D[V\ge s]\le
 \frac{\int_0^{1/s}\mathcal T_D(u)\,du}{1-e^{-1}}
 \lesssim\frac{v^{-1}(s)}{s}.
\end{equation}

\letterhead{Where the activity lies}%
Waves below $\delta v_L$ carry at most $O(\sqrt\delta\,t_L)$ topplings per grain since $v(\sqrt\delta\,t_L)\ge\delta v_L$ for $0<\delta<1$. Waves above $K v_L$ carry at most $O(t_L/K)$ by Eq.~\eqref{em:moment}. For small $\delta$ and large $K$, the remaining waves carry a fixed fraction of the activity. Since each contributes at most $K v_L$ topplings, their count per grain is $\gtrsim t_L/v_L$.

Choose the smallest box with $\delta v_L\ge s$. Then $t_L\asymp v^{-1}(s)$ and $v_L\asymp s$, so the lower bound matches Eq.~\eqref{em:upper}. Cumulative counts increase under box inclusion. Translating the small box to align each source with a fixed bulk site gives the lower bound there. Embedding a given box in a larger one and averaging over interior placements gives the upper bound [Eq.~\xEq{hd:result}]. At fixed $s$, local convergence, almost-sure avalanche finiteness and convergence of mean wave counts justify the infinite-volume limit~\cite{aj,jarai}. Now $v^{-1}(s)$ scales as $s^{2/3}$ in three dimensions and $\sqrt{s\ln s}$ in four. Dividing by $s$ gives Eq.~\eqref{eq:tail}.

\end{document}